\documentclass[aps,prl,reprint,longbibliography,nofootinbib,superscriptaddress,floatfix]{revtex4-2}

\usepackage{amsmath,amssymb,amsthm,graphicx}
\usepackage{newtxtext,newtxmath}
\usepackage{microtype}
\graphicspath{{figures/}}
\ifdefined\pdfgentounicode
  \input{glyphtounicode}
\fi
\usepackage{xcolor}
\usepackage[pdftitle={Collecting quantum information can require twice the memory needed to store it},pdfauthor={Roberto Menta and Vittorio Giovannetti},colorlinks=true,linkcolor=blue!50!black,citecolor=blue!50!black,urlcolor=blue!50!black]{hyperref}

\newcommand{\ket}[1]{\left|#1\right\rangle}
\newcommand{\bra}[1]{\left\langle #1\right|}
\newcommand{\proj}[1]{\ket{#1}\!\bra{#1}}
\newcommand{\cache}{\mathcal{M}}
\newcommand{\vac}{\mathrm{vac}}
\newcommand{\id}{\mathbf{1}}
\newcommand{\tr}{\operatorname{Tr}}
\newcommand{\kr}{\kappa}
\newcommand{\E}{\mathcal{E}}
\DeclareMathOperator{\Ad}{Ad}
\newcommand{\N}{\mathcal{N}}
\newcommand{\U}{\mathcal{U}}
\newcommand{\Cb}{\bar C}
\newcommand{\dV}{d_V}

\newtheorem{theorem}{Theorem}
\allowdisplaybreaks
\begin{document}

\title{Collecting quantum information can require twice the memory needed to store it}

\author{Roberto Menta}
\email{roberto.menta@sns.it}
\affiliation{NEST, Scuola Normale Superiore, I-56127 Pisa, Italy}
\affiliation{Massachusetts Institute of Technology, Cambridge, MA 02139, USA}

\author{Vittorio Giovannetti}
\email{vittorio.giovannetti@sns.it}
\affiliation{NEST, Scuola Normale Superiore, I-56127 Pisa, Italy}

\begin{abstract}
Collecting an unknown quantum state can require nearly twice as many qubits as storing it. We establish this separation for systems in which repeated local resets induce relaxation to a pure state while coherently transferring the initial quantum information to a memory. For any prescribed reset sequence, the minimum memory dimension equals the largest Kraus rank of the channels from the initial input to the system after each reset. We attain this minimum using only local access. For $n$ qubits accessed through one qubit at equal intervals, the sharp worst-case cost is $2n-1$ memory qubits. Within the full number-conserving class, complete transfer of free fermions through an end mode requires $n$ qubits, whereas generic Hamiltonians require $2n-o(n)$ qubits exactly when the number of resets grows superlinearly. For a nonlocal family, the memory dimension remains quadratic in the system dimension even at one percent error in half-diamond distance at every reset.
\end{abstract}

\maketitle
\raggedbottom

Quantum communication~\cite{Bose2007SpinChains}, Hamiltonian learning~\cite{BurgarthMaruyama2009}, and quantum sensing~\cite{Montenegro2022} often face the same limitation. Only a small fraction of the degrees of freedom of a many-body system is directly accessible. Internal interactions can help circumvent this limitation by conveying information from otherwise inaccessible regions of the system to a locally coupled external register. When such information is to be collected coherently, the size of the register becomes a fundamental resource.
A particularly appealing illustration of this mechanism is provided by the protocol for \emph{control by relaxation}~\cite{BG2007,BG2008}. A spin network relaxing towards a unique pure state progressively forgets its initial preparation. Remarkably, this very process can be exploited to coherently transfer the quantum information initially encoded in the network to an external memory, even when only a single spin is accessible. The same interactions that mediate quantum state transfer along spin chains~\cite{Bose2007SpinChains} can also be used to collect quantum information in a memory locally coupled to one end of the chain~\cite{GB2006}. Repeated swaps with freshly initialized memory cells reset the accessible spin, progressively transferring its correlations to the memory. If the induced dynamics drives the network towards a unique pure state irrespective of its initial preparation, the initial state of the entire network can be recovered from the memory with arbitrarily high fidelity.
Although a straightforward implementation of the protocol requires a memory whose size grows with the number of swaps, the quantum defragmentation algorithm~\cite{BG2010} allows one to keep it finite by coherently compressing the information accumulated after each swap. During the extraction process, however, the internal dynamics of the network can generate correlations whose coherent preservation requires additional memory space. Collecting an unknown quantum state may thus require a larger memory than storing it. Determining the minimum memory size required for a prescribed sequence of resets is the central problem addressed in this Letter.
We relate this minimum to the largest Kraus rank attained along the prescribed trajectory. Even within the class of number-conserving Hamiltonians, the memory cost can range from $n$ qubits for complete transfer of free fermions through an end mode to nearly $2n$ for generic dynamics.

\begin{figure}[t]
\centering
\includegraphics[width=\columnwidth]{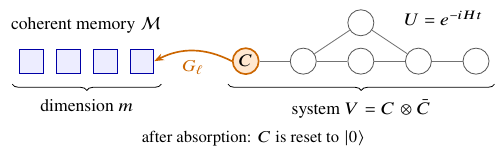}
\caption{Control by relaxation with a reusable memory. The Hamiltonian $H$ couples the port $C$ to the rest of the system, $\Cb$. After each interval of free evolution, $G_\ell$ acts on $C$ and the memory $\cache$, returning the port to the reset state $\ket0$.}
\label{fig:scheme}
\end{figure}

\emph{The model and optimal coherent memory.---}Let $V=C\otimes\Cb$ be a composite quantum system, with $C$ denoting the only directly accessible subsystem (hereafter referred to as the port) and $\Cb$ its inaccessible counterpart. The internal dynamics of $V$ is governed by a time-independent Hamiltonian $H$ coupling $C$ and $\Cb$. Throughout the Letter, we denote by $d_X$ the Hilbert-space dimension of a system $X$.
Following Ref.~\cite{BG2008}, we consider a sequence of $L$ free evolution intervals of durations $t_1,\ldots,t_L$, each followed by a local swap between $C$ and a fresh cell of an external quantum memory $\cache=\bigotimes_{\ell=1}^L M_\ell$. The cells $M_\ell$ are isomorphic to $C$ and are initially prepared in the same fiducial pure state $\ket0$. Specifically, at the end of the $\ell$th interval, during which $V$ evolves under $U_\ell=e^{-iHt_\ell}$, we swap $C$ with $M_\ell$. This operation transfers the state of $C$, together with all its correlations, to $M_\ell$ while resetting the port to $\ket0$. A direct implementation of this protocol thus requires a memory of dimension $d_C^L$.
At the level of the reduced dynamics of $V$, each swap induces the reset channel $\N(\rho)=\proj0_C\otimes\tr_C\rho$. We denote the free evolution channel by $\U_\ell=\Ad_{U_\ell}$, with $\Ad_U(\rho)=U\rho U^\dagger$. The channel mapping the initial state of $V$ to the state of $\Cb$ after $\ell$ resets is
\begin{equation}\label{eq:letter-channel}
 \E_\ell=\tr_C\circ\U_\ell\circ\N\circ\cdots\circ\N\circ\U_1,
\end{equation}
with $\E_1=\tr_C\circ\U_1$. The corresponding channel on the entire system is $\Phi_\ell(\rho)=\proj0_C\otimes\E_\ell(\rho)$.

We keep the Hamiltonian $H$, the number $L$ of resets, the evolution intervals $\{t_\ell\}$, and the fiducial state $\ket0$ fixed, while relaxing the requirement that each reset involve a fresh memory cell. To this end, we replace the individual swaps with arbitrary unitaries $G_\ell$ acting jointly on $C$ and a single reusable memory $\cache$ (Fig.~\ref{fig:scheme}). The memory starts in a pure state and includes all auxiliary degrees of freedom, none of which may be discarded during the protocol. We require that each $G_\ell$ reset $C$ to $\ket0$ for every initial state of $V$, including states entangled with an external reference $R$. This condition alone ensures that the prescribed trajectory is preserved. Indeed, $G_\ell$ leaves the joint state of $\Cb$ and $R$ unchanged, while the purity of the reset state ensures that $C$ factorizes from all other degrees of freedom.
We stress that, although motivated by control by relaxation~\cite{BG2007}, the above optimization problem is well defined irrespective of whether the prescribed dynamics drives $V$ towards a unique pure state.
The Kraus rank $\kr(\Phi)$ of a quantum channel $\Phi$ is the minimum number of Kraus operators needed to represent it or, equivalently, the minimum environment dimension in a Stinespring dilation~\cite{Stinespring1955,Choi1975,Watrous}. It coincides with the rank of the associated Choi matrix. In our case, the purity of the reset state implies $\kr(\Phi_\ell)=\kr(\E_\ell)=\operatorname{rank}\rho_\ell$, where
\begin{equation}\label{eq:letter-choi}
 \rho_\ell=(\E_\ell\otimes\mathrm{id}_R)(\proj\Phi)
\end{equation}
is the normalized Choi state of $\E_\ell$, with $\ket\Phi=d_V^{-1/2}\allowbreak\sum_i\ket i_V\ket i_R$ a maximally entangled state of $V$ and an isomorphic reference system $R$.
Since the memory starts in a pure state and nothing is discarded, the joint evolution through reset $\ell$ realizes a Stinespring dilation of $\Phi_\ell$ with $\cache$ as its environment. Hence $\dim\cache\ge\kr(\Phi_\ell)=\kr(\E_\ell)$. The following theorem shows that a single memory attaining the largest of these lower bounds suffices for the entire trajectory.

\begin{theorem}[Optimal coherent memory]\label{thm:optimal}
For any finite system $V=C\otimes\Cb$ and any prescribed intervals $t_1,\ldots,t_L$, the minimum coherent memory dimension of $\cache$ for exact resets along the trajectory~\eqref{eq:letter-channel} is
\begin{equation}\label{eq:letter-memory}
 m_{\mathrm{ex}}(L)=\max_{1\le\ell\le L}\kr(\E_\ell).
\end{equation}
One memory of this dimension realizes all $L$ resets using only port--memory unitaries.
\end{theorem}

\begin{proof}
The lower bound follows from the Stinespring argument given above. To prove its attainability, let $\dim\cache$ be equal to the right-hand side of Eq.~\eqref{eq:letter-memory}. We construct the unitaries $G_\ell$ recursively, assuming that the first $\ell-1$ resets have been successfully implemented.
Consider the joint state of $V$, $\cache$, and $R$ immediately after the free evolution $U_\ell$ and before the application of $G_\ell$. For the maximally entangled input $\ket\Phi$, this state is pure and its marginal on $\Cb\otimes R$ coincides with $\rho_\ell$. By the Schmidt decomposition, the complementary marginal on $C\otimes\cache$ is therefore supported on a subspace $\mathcal S_\ell$ of dimension $\dim\mathcal S_\ell=\operatorname{rank}\rho_\ell=\kr(\E_\ell)\leq\dim\cache$.
Crucially, the subspace $\mathcal S_\ell$ is independent of the initial state to be transferred. Indeed, the above marginal on $C\otimes\cache$ is precisely the one obtained by initializing $V$ in the maximally mixed state $\id_V/d_V$. Since the latter admits a convex decomposition containing any prescribed input state with nonzero weight, linearity and positivity of the evolution imply that the corresponding reduced state of $C\otimes\cache$ must have support contained in $\mathcal S_\ell$.
The dimensional bound on $\mathcal S_\ell$ allows us to map it isometrically into $\ket0_C\otimes\cache$ and to extend this isometry to a unitary $G_\ell$ on $C\otimes\cache$. By construction, $G_\ell$ resets the port to $\ket0$ for every input while leaving the joint state of $\Cb$ and $R$ unaffected. This completes the induction.
\end{proof}

If the memory is assembled from cells isomorphic to $C$ with $d_C>1$, Theorem~\ref{thm:optimal} gives the minimum number of cells required for $L$ prescribed resets,
\begin{equation}\label{eq:letter-cells}
 L_{\mathrm{mem}}^{\mathrm{opt}}
 =\left\lceil\log_{d_C}m_{\mathrm{ex}}(L)\right\rceil
 \leq\min\left\{L,\left\lceil\log_{d_C}(d_Vd_{\Cb})\right\rceil\right\}.
\end{equation}
Indeed, the original swap protocol uses $L$ cells, while the Kraus rank of each $\E_\ell$ cannot exceed the product $d_Vd_{\Cb}$ of its input and output dimensions. For an $n$-qubit system with a single-qubit port, at most $\min\{L,2n-1\}$ memory qubits therefore suffice, even in the absence of relaxation.

The unitaries $G_\ell$ can be chosen in advance, independently of the input. In coherent multiround protocols, the ranks of partial process Choi matrices determine the required ancillary dimensions~\cite{Bisio2011}, whereas access to classical side information changes the optimization~\cite{Bisio2012}. Here the input is supplied only once, and the ranks of the reduced channels suffice despite the restriction to local access.
The connection with the quantum defragmentation algorithm~\cite{BG2010} becomes apparent by writing the joint state after the $\ell$th swap, for each basis input $\ket i_V$, as
$|\Psi_i^{(\ell)}\rangle_{V\cache}
 =\sum_x\ket{x}_V|\xi_{xi}^{(\ell)}\rangle_{\cache}$,
where the $d_V^2$ generally unnormalized memory vectors need not be linearly independent. Indeed, since
$\langle\xi_{yj}^{(\ell)}|\xi_{xi}^{(\ell)}\rangle
 =\bra x\Phi_\ell(\ket i\bra j)\ket y$,
their Gram matrix is the transpose of the unnormalized Choi matrix of $\Phi_\ell$. Thus only $\kr(\Phi_\ell)=\kr(\E_\ell)$ independent memory vectors are needed at step $\ell$.

In Ref.~\cite{BG2010} a dedicated cell receives the port state before compression. Restoring this cell to $\ket0$ after every step, including the last, leaves the remaining memory to purify $\rho_\ell$, raising the minimum total dimension to $d_Cm_{\mathrm{ex}}(L)$. The unitaries $G_\ell$ dispense with this cell by combining reset and compression.

Compression preserves the recovery fidelity since the two memory records are related by an isometry on their supports. If $\E_L$ is within diamond distance $\delta$ of a pure replacement channel, a decoder on $\cache$ recovers the input with diamond-norm error $O(\sqrt{\delta})$~\cite{KSW2008}. We exclude decoding resources from the memory cost.

\emph{Worst-case memory cost for relaxing systems.---}We consider equally spaced resets,
setting $t_\ell=t\neq0$ for all $\ell$ and $U=e^{-iHt}$.
Since each reset returns $C$ to its fiducial state $\ket0$, the evolution
of $\Cb$ after the first reset is governed by repeated applications of the channel
\begin{equation}\label{eq:reduced-channel}
 \Lambda(\sigma)=\tr_C\!\left[U(\proj 0_C\otimes\sigma)U^\dagger\right].
\end{equation}
Accordingly, the channel introduced in Eq.~\eqref{eq:letter-channel} can be expressed as $\E_\ell=\Lambda^{\ell-1}\circ\tr_C\circ\Ad_U$, implying $\kr(\E_\ell)=d_C\kr(\Lambda^{\ell-1})$. Indeed, precomposition with $U$ only changes the reference basis, while tracing out $C$ contributes a maximally mixed reference factor of rank $d_C$ to the normalized Choi state. Denoting by $A_s={}_C\!\bra s U\ket0_C$ the Kraus operators of $\Lambda$, a Kraus representation of $\Lambda^k$ is provided by all products $A_{s_k}\cdots A_{s_1}$ of length $k$, hereafter referred to as words. The dimension of their linear span coincides with $\kr(\Lambda^k)$.

Let $D=d_{\Cb}$ and assume that $\Cb$ relaxes towards a pure state, which we identify without loss of generality with $\ket0_{\Cb}$, i.e., $\lim_{k\to\infty}\Lambda^k(\sigma)=\proj0_{\Cb}$ for every initial state $\sigma$ of $\Cb$. As a fixed point of $\Lambda$, this state satisfies $\sum_s A_s\proj0 A_s^\dagger=\proj0$. Its purity implies that $\ket0$ is a common eigenvector of all the Kraus operators $A_s$ and hence of all their products. In a basis with $\ket0$ as its first element, every word therefore has $D-1$ prescribed zeros in its first column. The dimension of their linear span cannot exceed $D^2-D+1$, yielding, by Theorem~\ref{thm:optimal},
\begin{equation}\label{eq:sharp}
 m_{\mathrm{ex}}(L)\le d_C(D^2-D+1).
\end{equation}
Remarkably, this bound is tight. For $d_C\geq2$ and $D\geq2$, let $S$ be a unitary on $\Cb$ that leaves $\ket0$ unchanged while cyclically permuting the remaining basis vectors $\ket1,\ldots,\ket{D-1}$. A channel $\Lambda$ saturating Eq.~\eqref{eq:sharp} can be constructed using only two nonvanishing Kraus operators,
\begin{equation}
 T=S \; \big(\id-(1-r)\proj1\big),\qquad Q=\sqrt{1-r^2}\;
 |u\rangle\langle 1|,
\end{equation}
where $0<r<1$ and $\ket u=(\ket0+\ket1)/\sqrt2$. The cyclic permutation periodically brings the population of each excited level to $\ket1$, from which a fraction $(1-r^2)/2$ is transferred to $\ket0$.
Despite the convergence towards a pure state, the products of $T$ and $Q$ of length $2(D-1)$ span the entire space of operators mapping $\ket0$ into its own span. As shown in Sec.~\ref{app:saturation} of the Supplemental Material~\cite{SM}, the bound~\eqref{eq:sharp} is thus attained after at most $2D-1$ resets.
For an $n$-qubit system accessed through a single qubit, Eq.~\eqref{eq:sharp} gives a maximum memory dimension of $2^{2n-1}-2^n+2$, corresponding to $2n-1$ memory qubits, or $2n$ if a dedicated swap cell is employed. Thus, although relaxation reduces the dimensional bound for $n>1$, the general upper bound of $2n-1$ memory qubits derived from Eq.~\eqref{eq:letter-cells} remains tight.

The prescribed reset schedule matters even for two qubits. In the example of Sec.~\ref{app:two-qubit}, resetting the port after each of four equal intervals requires a memory of dimension six. Resetting it only after the second and fourth intervals allows perfect recovery in the same total evolution time with a memory of dimension four.

\emph{Excitation-number-conserving dynamics.---}We retain the single-qubit port and equally spaced resets,
and restrict our attention to Hamiltonians that conserve
the total number of excitations.
 Let $b=n-1$ and $d_V=2^n$, and denote the vacuum of $\Cb$ by $\ket{\vac}_{\Cb}=\ket0^{\otimes b}$. Consider first a quadratic fermionic Hamiltonian with the port first in Jordan--Wigner order. In this case the transfer of an arbitrary many-body state is entirely determined by the propagation of the $n$ single-particle modes. In the original swap protocol, each reset adds a row to the matrix of one-particle transfer amplitudes from the input modes to the memory cells. If this matrix has rank $r_L$ after $L$ resets, the memory record spans the Fock space of $r_L$ independent modes, giving $\kr(\E_L)=2^{r_L}$. Since the resets are equally spaced, successive rows are generated by repeated application of the same linear map. Once a row lies in the span of its predecessors, no subsequent row can enlarge this span. Complete asymptotic transfer requires all $n$ input modes to reach the memory independently. Hence, whenever such transfer is possible, $r_L$ must increase by one at each reset until it reaches $n$. By Theorem~\ref{thm:optimal},
\begin{equation}\label{eq:free-memory}
 m_{\mathrm{ex}}(L)=2^{\min(L,n)}.
\end{equation}
Thus, for free fermions, a memory large enough to store the initial state also suffices to collect it. Interestingly, all $n$ memory qubits are already needed at the $n$th reset, even though the transfer may still be far from complete. The optimal protocol can be implemented using only passive fermionic linear optics on the port and memory~\cite{TerhalDiVincenzo2002,JozsaMiyake2008}. Section~\ref{app:ff} of the Supplemental Material~\cite{SM} details the construction and establishes complete transfer for a homogeneous XX chain sampled at one end at unit intervals.

To see why excitation-number conservation alone does not guarantee that $n$ memory qubits suffice, consider the two Kraus operators $T=A_0$ and $Q=A_1$ of $\Lambda$. They correspond to the port being empty or occupied, respectively, immediately before a reset. We shall refer to each occurrence of $Q$ in a word as a click, with the understanding that no measurement is performed. While $T$ preserves the excitation number in $\Cb$, each click lowers it by one.

A word with $j$ clicks can therefore connect only pairs of states of $\Cb$ whose excitation numbers differ by $j$. Counting such pairs in the computational basis gives $P_j=\binom{2b}{b-j}$ allowed matrix entries. Words with different numbers of clicks have disjoint support in this basis. Crucially, even for a fixed number of clicks, different emission times can give rise to linearly independent words, thereby increasing the dimension of the memory required to preserve the record coherently.

\begin{figure*}[t]
\centering
\includegraphics[width=0.87\textwidth]{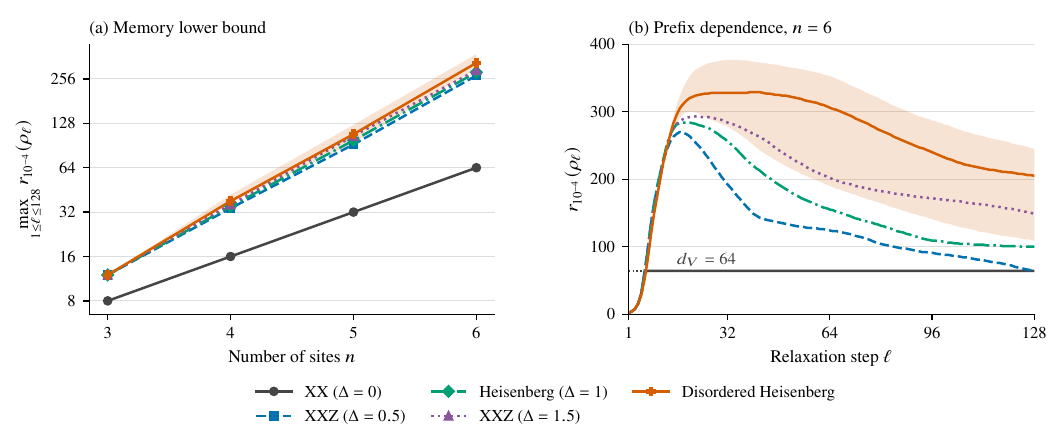}
\caption{Memory lower bounds for open chains at $\epsilon=10^{-4}$. (a) Peak over 128 resets. (b) Bound at each reset for six spins. The XX curve coincides with the reference line at $d_V=64$ from reset 7 onward. For disordered chains we show the median and range of three realizations.}
\label{fig:letter-smooth}
\end{figure*}

For $n\ge2$ and fixed $t\ne0$, we show that a generic number-conserving Hamiltonian drives $\Cb$ towards the vacuum under repeated resets. The minimum memory dimension $m_{\mathrm{ex}}(L)$ first reaches its saturation value $m_\infty$ at reset $L^*$, with
\begin{equation}\label{eq:letter-plateau}
 L^*=\binom{2n-2}{n-2}+1,\quad m_{\infty}=\frac{d_V^2}{4}+2-\binom{2n-2}{n-1}.
\end{equation}
Here genericity refers to an open dense set of full measure in the space of all number-conserving Hamiltonians at fixed $t$. This space includes arbitrary many-body couplings, so the result need not hold for a given class of local interactions. Since $4^b/2<m_\infty\le4^b$, the saturated memory requires exactly $2n-2$ qubits, only one fewer than in the worst case for relaxation towards a pure state.

The single-click sector fixes $L^*$. At length $k=L-1$, only $k$ words contain a single click, so spanning this sector requires $k\ge P_1$. A Vandermonde argument shows that $k=P_1$ generically suffices for every sector with $j\ge1$ (Sec.~\ref{app:u1}). Including the sole zero-click word $T^k$ and the first reset gives $m_\infty=2(1+\sum_{j=1}^b P_j)$, as in Eq.~\eqref{eq:letter-plateau}.

Although $L^*$ grows exponentially with $n$, generic number-conserving dynamics require $2n-o(n)$ memory qubits by reset $L_n$ if and only if $L_n/n\to\infty$ (Sec.~\ref{app:polyprefix}). This bound concerns memory growth and gives no uniform relaxation rate.

\emph{Approximate resets.---}For systems that relax to the vacuum, the limiting channel has Kraus rank $d_V$. At any finite time, however, even arbitrarily small nonzero eigenvalues of the Choi state contribute to the exact memory cost.
To assess how much memory can be saved by allowing imperfect resets, we impose a uniform error tolerance. At each step $\ell\le L$ we require $\tfrac12\|\widetilde\Phi_\ell-\Phi_\ell\|_\diamond\le\epsilon<1$, where $\widetilde\Phi_\ell$ is the implemented channel to $V$ and $\Phi_\ell(\rho)=\proj0_C\otimes\E_\ell(\rho)$ the target. This bounds the trace distance even for entangled inputs. The memory starts pure and nothing is discarded.

For eigenvalues $p_a^{(\ell)}$ of $\rho_\ell$ in decreasing order, define the smooth rank
\begin{equation}\label{eq:letter-smooth}
 r_\epsilon(\rho_\ell)=\min\Big\{r:\sum_{a=1}^r p_a^{(\ell)}\ge1-\epsilon\Big\}.
\end{equation}
For input $\ket\Phi$, the memory purifies the output on $V\otimes R$. The output support has dimension at most $m=\dim\cache$. By the trace distance bound, that support captures at least $1-\epsilon$ of the target $\proj0_C\otimes\rho_\ell$. The $m$ largest eigenvalues must carry at least this weight, so
\begin{equation}\label{eq:letter-smooth-bound}
 m\ge R_\epsilon(L):=\max_{1\le\ell\le L}r_\epsilon(\rho_\ell).
\end{equation}
The bound holds even with full access to $V$. It is tight at $\epsilon=0$ but can be strict for $\epsilon>0$. For related approximation bounds see Ref.~\cite{LancienWinter2024}.

Can a quadratic cost survive a fixed error? For every $b\ge256$ we construct a nonlocal number-conserving Hamiltonian that drives $\Cb$ to the vacuum under repeated resets. At some step $L=O(d_V^4)$ we obtain
\begin{equation}\label{eq:letter-robust}
 m\ge d_V^2/20{,}000\qquad(\epsilon=10^{-2}).
\end{equation}
In the effective dynamics generated by repeated weak interactions, a slow first emission triggers a faster cascade. Fluctuations in the onset of the cascade spread a finite fraction of the Choi weight over order $d_V^2$ orthogonal directions. Section~\ref{app:robust} derives Eq.~\eqref{eq:letter-robust} and establishes its stability under sufficiently small number-conserving perturbations at each fixed size.

A cyclic permutation brings each qubit to the port once in $n$ steps. For this cycle and $L\ge n$, Eq.~\eqref{eq:letter-smooth-bound} gives $R_\epsilon(L)=\lceil(1-\epsilon)d_V\rceil$, yet the optimum is $d_V$ for all $0\le\epsilon<1$. A smaller memory would leave some input with zero amplitude on the system vacuum at step $n$. At one percent error this optimum persists for nearby number-conserving unitaries. The controller stores the first $n$ outputs exactly and then lets the system evolve freely. Both the target and the actual system remain close to the vacuum. In the same neighborhood the generic exact cost is quadratic for $L\ge L^*$ (Sec.~\ref{app:linearapprox}).

\emph{Local spin chains.---}To assess the relevance of these results for physically
local Hamiltonians, we numerically investigate the
memory requirements of open $XXZ$ spin chains comprising
three to six spins, with only one end spin accessible
(see Fig.~\ref{fig:letter-smooth}). We use uniform XXZ bonds $(X_iX_{i+1}+Y_iY_{i+1}+\Delta Z_iZ_{i+1})/2$ and include three disordered Heisenberg chains per size.
For six spins with uniform Heisenberg couplings ($\Delta=1$) and one percent error, $r_\epsilon(\rho_\ell)$ peaks at $151$ at reset $15$ and falls to $64$ by reset $128$. The peak requires at least eight qubits. The last step alone certifies only six. At $\epsilon=10^{-4}$ the peak reaches $284$ at reset $18$. For the XX chain ($\Delta=0$), $R_\epsilon(128)=d_V$ at all tested sizes and tolerances (Sec.~\ref{app:num}, Table~\ref{tab:spinpeaks}).

\emph{Conclusion.---}The distinction between storing a quantum state and collecting it has a simple physical origin. Consider $n$ qubits maximally entangled with a reference. After perfect transfer, $n$ memory qubits suffice to purify the reference. At each intermediate reset the memory must purify $\Cb$ and the reference together. Their joint state can have rank far greater than $2^n$.

Two systems can relax to the same vacuum and still require very different memories. For number-conserving free fermions, the entire record of transfer through an end mode fits in $n$ memory modes. For generic number-conserving Hamiltonians, different emission times can yield many more independent records. The cost reaches $2n-o(n)$ qubits within $\lceil n\log_2 n\rceil$ equally spaced resets and eventually saturates at $2n-2$.
With a one percent tolerance in half-diamond distance at every reset, $n$ qubits suffice near a cyclic permutation, whereas our nonlocal family still requires nearly $2n$.

\emph{Acknowledgments.---}RM acknowledges financial support from the European Union (ERC StG ETQO, Grant Agreement No.\ 101165230).
The authors used large language models, including OpenAI Codex, to assist with mathematical arguments, numerical analysis, and manuscript preparation. The authors take responsibility for the scientific content and conclusions.

\bibliography{biblio}

@article{BurgarthMaruyama2009,
  author  = {Burgarth, Daniel and Maruyama, Koji},
  title   = {Indirect {Hamiltonian} identification
             through a small gateway},
  journal = {New J. Phys.},
  volume  = {11},
  pages   = {103019},
  year    = {2009},
  doi     = {10.1088/1367-2630/11/10/103019}
}

@article{Montenegro2022,
  author  = {Montenegro, Victor and Jones, Gareth Si{\^o}n
             and Bose, Sougato and Bayat, Abolfazl},
  title   = {Sequential Measurements for Quantum-Enhanced
             Magnetometry in Spin Chain Probes},
  journal = {Phys. Rev. Lett.},
  volume  = {129},
  pages   = {120503},
  year    = {2022},
  doi     = {10.1103/PhysRevLett.129.120503}
}

@article{BG2007,
  author  = {Burgarth, Daniel and Giovannetti, Vittorio},
  title   = {Full control by locally induced relaxation},
  journal = {Phys. Rev. Lett.},
  volume  = {99},
  pages   = {100501},
  year    = {2007},
  doi     = {10.1103/PhysRevLett.99.100501}
}

@inproceedings{BG2008,
  author    = {Burgarth, Daniel and Giovannetti, Vittorio},
  title     = {A protocol for cooling and controlling composite systems by local interactions},
  booktitle = {Quantum Information and Many Body Quantum Systems},
  editor    = {Ericsson, M. and Montangero, S.},
  publisher = {Edizioni della Normale},
  address   = {Pisa},
  pages     = {17},
  year      = {2008},
  url       = {https://arxiv.org/abs/0710.0302}
}

@article{Bose2007SpinChains,
  author  = {Bose, Sougato},
  title   = {Quantum communication through spin chain dynamics: an introductory overview},
  journal = {Contemp. Phys.},
  volume  = {48},
  number  = {1},
  pages   = {13--30},
  year    = {2007},
  doi     = {10.1080/00107510701342313}
}

@article{GB2006,
  author  = {Giovannetti, Vittorio and Burgarth, Daniel},
  title   = {Improved transfer of quantum information using a local memory},
  journal = {Phys. Rev. Lett.},
  volume  = {96},
  pages   = {030501},
  year    = {2006},
  doi     = {10.1103/PhysRevLett.96.030501}
}

@article{BG2010,
  author  = {Burgarth, Daniel and Giovannetti, Vittorio},
  title   = {Quantum defragmentation algorithm},
  journal = {Phys. Rev. A},
  volume  = {82},
  pages   = {024302},
  year    = {2010},
  doi     = {10.1103/PhysRevA.82.024302}
}

@article{Stinespring1955,
  author  = {Stinespring, W. F.},
  title   = {Positive functions on {$C^*$}-algebras},
  journal = {Proc. Am. Math. Soc.},
  volume  = {6},
  pages   = {211--216},
  year    = {1955},
  doi     = {10.2307/2032342}
}

@article{Choi1975,
  author  = {Choi, Man-Duen},
  title   = {Completely positive linear maps on complex matrices},
  journal = {Linear Algebra Appl.},
  volume  = {10},
  pages   = {285--290},
  year    = {1975},
  doi     = {10.1016/0024-3795(75)90075-0}
}

@book{Watrous,
  author    = {Watrous, John},
  title     = {The Theory of Quantum Information},
  publisher = {Cambridge University Press},
  address   = {Cambridge},
  year      = {2018},
  doi       = {10.1017/9781316848142}
}

@article{Bisio2011,
  author  = {Bisio, Alessandro and D'Ariano, Giacomo Mauro and Perinotti, Paolo and Chiribella, Giulio},
  title   = {Minimal computational-space implementation of multiround quantum protocols},
  journal = {Phys. Rev. A},
  volume  = {83},
  pages   = {022325},
  year    = {2011},
  doi     = {10.1103/PhysRevA.83.022325}
}

@article{Bisio2012,
  author  = {Bisio, Alessandro and D'Ariano, Giacomo Mauro and Perinotti, Paolo and Sedl{\'a}k, Michal},
  title   = {Memory cost of quantum protocols},
  journal = {Phys. Rev. A},
  volume  = {85},
  pages   = {032333},
  year    = {2012},
  doi     = {10.1103/PhysRevA.85.032333}
}

@article{KSW2008,
  author  = {Kretschmann, Dennis and Schlingemann, Dirk and Werner, Reinhard F.},
  title   = {The information-disturbance tradeoff and the continuity of {Stinespring}'s representation},
  journal = {IEEE Trans. Inf. Theory},
  volume  = {54},
  pages   = {1708--1717},
  year    = {2008},
  doi     = {10.1109/TIT.2008.917696}
}

@article{TerhalDiVincenzo2002,
  author  = {Terhal, Barbara M. and DiVincenzo, David P.},
  title   = {Classical simulation of noninteracting-fermion quantum circuits},
  journal = {Phys. Rev. A},
  volume  = {65},
  pages   = {032325},
  year    = {2002},
  doi     = {10.1103/PhysRevA.65.032325}
}

@article{JozsaMiyake2008,
  author  = {Jozsa, Richard and Miyake, Akimasa},
  title   = {Matchgates and classical simulation of quantum circuits},
  journal = {Proc. R. Soc. A},
  volume  = {464},
  pages   = {3089--3106},
  year    = {2008},
  doi     = {10.1098/rspa.2008.0189}
}

@footnote{SM,
  note = {See the Supplemental Material for proofs and additional details}
}

@misc{Zhao2026,
  author        = {Zhao, Haimeng and Zlokapa, Alexander and Neven, Hartmut and Babbush, Ryan and Preskill, John and McClean, Jarrod R. and Huang, Hsin-Yuan},
  title         = {Exponential quantum advantage in processing massive classical data},
  year          = {2026},
  eprint        = {2604.07639},
  archivePrefix = {arXiv}
}

@article{LancienWinter2024,
  author  = {Lancien, C{\'e}cilia and Winter, Andreas},
  title   = {Approximating quantum channels by completely positive maps with small {Kraus} rank},
  journal = {Quantum},
  volume  = {8},
  pages   = {1320},
  year    = {2024},
  doi     = {10.22331/q-2024-04-30-1320}
}

\flushbottom
\onecolumngrid
\clearpage
\pdfbookmark[0]{Supplemental Material}{supplemental-material}
\begin{center}
  {\bfseries {\Large Supplemental Material}\\[2pt] \bfseries \large Collecting quantum information can require twice the memory needed to store it}
\end{center}

\setcounter{secnumdepth}{2}
\renewcommand{\thesection}{S\arabic{section}}
\numberwithin{equation}{section}
\renewcommand{\theHsection}{supplement.\arabic{section}}
\renewcommand{\theHequation}{\theHsection.\arabic{equation}}

\section{Saturation of the worst-case memory bound}\label{app:saturation}

We establish the tightness of Eq.~\eqref{eq:sharp} of the Letter by constructing a channel that drives $\Cb$ towards a unique pure state while attaining the largest Kraus rank of its iterates compatible with this requirement. We allow for arbitrary dimensions $d_C\geq2$ and $D=d_{\Cb}\geq2$. For $D=1$ the first reset already attains the bound.

\subsection{Construction of the channel}

Let $h=D-1$ and introduce an orthonormal basis $\{\ket0,\ket1,\ldots,\ket h\}$ of $\Cb$. The unitary
\begin{equation}
 S=\proj0+\sum_{j=1}^{h-1}\ket{j+1}\bra j+\ket1\bra h
\end{equation}
leaves $\ket0$ invariant and cyclically permutes the remaining basis vectors. As in the Letter, for $0<r<1$ and $\ket u=(\ket0+\ket1)/\sqrt2$, we set
\begin{equation}
 T=S[\id-(1-r)\proj1],\qquad Q=\sqrt{1-r^2}\ket u\bra1.
\end{equation}
Since $T^\dagger T=\id-(1-r^2)\proj1$ and $Q^\dagger Q=(1-r^2)\proj1$, the map $\Lambda(\sigma)=T\sigma T^\dagger+Q\sigma Q^\dagger$ is completely positive and trace preserving. Furthermore, the isometry
\begin{equation}
 \ket0_C\ket\psi_{\Cb}\longmapsto\ket0_C T\ket\psi_{\Cb}+\ket1_C Q\ket\psi_{\Cb}
\end{equation}
extends to a unitary $U$ on $C\otimes\Cb$. For any prescribed interval $t\neq0$, a spectral decomposition of $U$ yields a time-independent Hamiltonian $H$ such that $U=e^{-iHt}$. This realizes $\Lambda$ within the setting of Eq.~\eqref{eq:reduced-channel} of the Letter.

\subsection{Relaxation towards a unique pure state}

Since $T\ket0=\ket0$ and $Q\ket0=0$, the state $\proj0$ is a fixed point of $\Lambda$. To establish convergence, observe that $T$ permutes the basis vectors up to multiplicative factors, while $Q$ annihilates all but $\ket1$. The populations therefore evolve independently of the coherences. In particular,
\begin{equation}
 \Lambda(\proj1)=r^2 S\proj1 S^\dagger+(1-r^2)\proj u,
 \qquad \Lambda(\proj j)=S\proj j S^\dagger\quad (2\leq j\leq h).
\end{equation}
Thus a fraction $(1-r^2)/2$ of the population at $\ket1$ is irreversibly transferred to $\ket0$ at each step. Owing to the cyclic action of $S$, the population initially in any excited level undergoes at least one such transfer within $h$ steps.

Denoting the population outside $\ket0$ by $p_\perp(\sigma)=\tr[(\id-\proj0)\sigma]$, we obtain $p_\perp(\Lambda^h(\sigma))\leq[(1+r^2)/2]p_\perp(\sigma)$. Since $p_\perp$ cannot increase under $\Lambda$, iteration gives
\begin{equation}
 p_\perp(\Lambda^k(\sigma))\leq\left(\frac{1+r^2}{2}\right)^{\lfloor k/h\rfloor}p_\perp(\sigma).
\end{equation}
The trace-distance bound $\tfrac12\|\Lambda^k(\sigma)-\proj0\|_1\leq\sqrt{p_\perp(\Lambda^k(\sigma))}$ then establishes convergence to $\proj0$ for every initial state, including those with coherences in the chosen basis.

\subsection{Saturation of the Kraus-rank bound}

We now show that the words of length $2h$ in $T$ and $Q$ span the entire space of operators mapping $\ket0$ into its own span. We first construct $D(D-1)$ linearly independent words with vanishing first column and then exhibit an additional word whose first column is nonzero.

Consider the family
\begin{equation}\label{eq:sm-words}
 W_{ac}=T^a Q^{2h-a-c}T^c,\qquad 0\leq a\leq h,\quad 0\leq c<h.
\end{equation}
The exponent of $Q$ is always positive. Since $Q$ has rank one, $Q^p=(1-r^2)^{p/2}\langle1|u\rangle^{p-1}\ket u\bra1$ for every integer $p\geq1$. As $\langle1|u\rangle=1/\sqrt2$, we have
\begin{equation}
 W_{ac}=\gamma_{ac}(T^a\ket u)(\bra1 T^c),\qquad \gamma_{ac}\neq0.
\end{equation}
The row vectors $\{\bra1 T^c\}_{c=0}^{h-1}$ coincide, up to a permutation, with $\{\bra1,\ldots,\bra h\}$. It thus suffices to show that the $h+1$ column vectors $\{T^a\ket u\}_{a=0}^h$ span $\Cb$.

Indeed, $T^h\ket1=r\ket1$ and $T^h\ket0=\ket0$ imply $\ket u-T^h\ket u=(1-r)\ket1/\sqrt2$. Hence $\ket1$ and, consequently, $\ket0$ belong to the span. For $1\leq a<h$ we further have
\begin{equation}
 T^a\ket u=\frac{1}{\sqrt2}\left(\ket0+r\ket{a+1}\right),
\end{equation}
which supplies all the remaining basis vectors.

The $h(h+1)=D(D-1)$ words in Eq.~\eqref{eq:sm-words} therefore form a basis for the space of matrices with vanishing first column. Since $T^{2h}\ket0=\ket0$, the word $T^{2h}$ supplies one further independent direction. Together with the upper bound in the Letter, this gives $\kr(\Lambda^{2h})=D^2-D+1$. Finally, using $\kr(\E_\ell)=d_C\kr(\Lambda^{\ell-1})$ and accounting for the first reset, Theorem~\ref{thm:optimal} yields
\begin{equation}
 m_{\mathrm{ex}}(L)=d_C(D^2-D+1),\qquad L\geq2D-1.
\end{equation}

\subsection{Dependence on the reset schedule for two qubits}\label{app:two-qubit}

Consider a two-qubit system with the first qubit as the port. Let $U$ leave $\ket{00}$ unchanged, exchange $\ket+=(\ket{01}+\ket{10})/\sqrt2$ with $\ket{11}$, and map $\ket-=(\ket{01}-\ket{10})/\sqrt2$ into $i\ket-$. The Kraus operators of $\Lambda$ are $T=A_0=\operatorname{diag}(1,i/2)$ and $Q=A_1=(\ket1/\sqrt2-i\ket0/2)\bra1$. Each application of $\Lambda$ reduces the excited-state population by one quarter, ensuring relaxation towards $\ket0$.

The products $TQ$ and $QT$ span the space of $2\times2$ matrices with vanishing first column, while $T^2$ provides a third independent direction. Hence $\kr(\Lambda^2)=3$ and $\kr(\E_3)=6$. By Theorem~\ref{thm:optimal} and Eq.~\eqref{eq:sharp}, resetting the port after each of four consecutive intervals requires a memory of dimension six.

If only final recovery is required, the reset schedule can be changed. Since $U^2$ acts as the identity on the symmetric subspace and changes the sign of the antisymmetric state $\ket-$, it exchanges the two qubits. Swapping the port with fresh cells after intervals two and four therefore transfers the two input qubits to the memory in reverse order. A memory of dimension four suffices for perfect recovery in the same total evolution time.

\section{Why free fermions need only the absorbed modes}\label{app:ff}

In this and the following sections devoted to spin systems, the port $C$ is a single qubit and $\Cb$ consists of the remaining $b=n-1$ qubits. The vacuum on $\Cb$ is $\ket{\vac}_{\Cb}=\ket0^{\otimes b}$. On the full system it is $\ket{\vac}_V=\ket0_C\otimes\ket{\vac}_{\Cb}$. The same unitary $U=e^{-iHt}$ precedes each reset to $\ket0_C$. References are numbered as in the Letter. For the channel $\Lambda$ on $\Cb$ of Eq.~\eqref{eq:reduced-channel}, write $A_s=(\bra s_C\otimes\id)U(\ket0_C\otimes\id)$, $s=0,1$. The first reset gives $\E_\ell=\Lambda^{\ell-1}\circ\tr_C\circ\Ad_U$. Ordering the reference $R=R_C\otimes R_{\Cb}$ before the output in both normalized Choi states, we have
\begin{equation}
 \rho_\ell=(U^{\mathsf T}\otimes\id_{\Cb})\left[\frac{\id_{R_C}}{2}\otimes J(\Lambda^{\ell-1})\right](U^{\mathsf T}\otimes\id_{\Cb})^\dagger .
\end{equation}
Here $J(\Lambda^{\ell-1})$ acts on $R_{\Cb}\otimes\Cb$. Tracing out the port leaves $R_C$ maximally mixed, and precomposition by $U$ acts on the reference by $U^{\mathsf T}$. Each eigenvalue of $J(\Lambda^{\ell-1})$ thus contributes two eigenvalues of half its size to $\rho_\ell$. In particular, $\kr(\E_\ell)$ is twice the dimension of the span of length-$(\ell-1)$ words in $A_0,A_1$.

Let $H$ be quadratic and number conserving in fermionic modes ordered with the port first. We set the vacuum energy to zero, which removes only an overall phase. We allow all qubit inputs, with no parity restriction. In the fresh-cell protocol the port is swapped with vacuum qubits $m_1,\dots,m_L$. In the Jordan--Wigner order $m_L,\ldots,m_1,C,\bar C$, the strings in $H$ stay inside $V$. The qubit swap into the empty mode $m_\ell$ and the fermionic transposition differ by the sign
\begin{equation}
 (-1)^{n_{m_\ell}\sum_{j<\ell}n_{m_j}}.
\end{equation}
Here $n_{m_\ell}$ is the occupation of cell $m_\ell$ just after its swap. An emitted fermion crosses the earlier record modes on its way to $m_\ell$, acquiring one minus sign for each occupied mode it crosses. Each sign commutes with later steps. Their product $(-1)^{N_M(N_M-1)/2}$ acts on the record alone, where $N_M=\sum_\ell n_{m_\ell}$. This record unitary leaves the reduced system channel unchanged.

In the fermionic realization, for each input orbital $i$ denote the final components in memory and system by $u_i$ and $v_i$, respectively. Set $r_L=\dim\operatorname{span}\{u_i\}$. An input Slater determinant with occupied set $I$ evolves to $\bigwedge_{i\in I}(v_i+u_i)$. Its memory components belong to the exterior algebra of $\operatorname{span}\{u_i\}$, and the components with the system in the vacuum include every product $\bigwedge_{i\in I}u_i$. Those products span the algebra, so the support in memory has dimension $2^{r_L}$. For a maximally entangled input, the memory state and the Choi state on $\Cb$ and the reference are marginals of the same pure state and have equal rank. Thus $\kr(\E_L)=2^{r_L}$.

Write $w$ for the one-particle unitary, $\ket c$ for the port orbital, and $F=(\id-\proj c)w$ for the evolution of the component left in the system after a swap. The row $g_\ell$ of amplitudes transferred to cell $\ell$ and the Gram matrix of the absorbed orbitals are
\begin{equation}
 g_\ell=\bra c wF^{\ell-1},\qquad
 G_L^{\mathrm{abs}}=\sum_{\ell=1}^L g_\ell^\dagger g_\ell
 =\id-(F^L)^\dagger F^L.
\end{equation}
The last equality telescopes because $g_1^\dagger g_1=\id-F^\dagger F$. In particular $r_L=\operatorname{rank}G_L^{\mathrm{abs}}=\dim\operatorname{span}\{g_1,\ldots,g_L\}$. If $g_{\ell+1}$ lies in the preceding span, right multiplication by $F$ maps that span into itself, so no later row can enlarge it. Complete relaxation to the vacuum requires $F^L\to0$ by considering one-particle inputs. Conversely, for any qubit input the expected number of particles left in the system is at most $n\|F^L\|^2$, by applying $F^L$ to the one-particle density matrix. This bounds the nonvacuum probability. Thus complete transfer is equivalent to $F^L\to0$, and the Gram matrix then approaches the identity. Consequently the span gains one dimension at each step until $r_L=n$. Theorem~\ref{thm:optimal} gives Eq.~\eqref{eq:free-memory}.

Under this complete-transfer assumption, for $L\le n$ fermionic swaps into $L$ fresh modes already attain the optimum. For longer runs, order $n$ memory modes immediately before the port. Before each reset the $n$ evolved input orbitals project onto a space of dimension at most $n$ in the $n+1$ controllable modes. A one-particle unitary rotates that subspace into the memory modes. Its action on each exterior power empties the port for every input. Since the controllable modes are consecutive, passive fermionic linear optics on the port and memory implements the rotation \cite{TerhalDiVincenzo2002,JozsaMiyake2008}.

For the homogeneous XX chain of Sec.~\ref{app:num}, the one-particle Hamiltonian is the path adjacency matrix. Its eigenvalues are $2\cos(q\pi/(n+1))$, $1\le q\le n$, and the eigenvectors have nonzero port amplitude proportional to $\sin(q\pi/(n+1))$. At unit sampling time the eigenphases are distinct, since the spectral width is below $4<2\pi$. Let $w_\perp$ be the compression of $w$ to the one-particle subspace of $\Cb$, orthogonal to the port orbital $\ket c$. An eigenvector of $w_\perp$ with eigenvalue of modulus one would lose no norm under projection. It would therefore be an eigenvector of $w$ with zero amplitude at the port. Hence $w_\perp$ has spectral radius less than one. After the first step, $F$ acts as $w_\perp$, so $F^L\to0$. At other times the phases can coincide and produce a dark mode. For example, at $n=2$ and $t=\pi$ the one-particle unitary is $-\id$.

\section{Generic saturation and the first plateau}\label{app:u1}

We use charge to mean excitation number. Let $d_h=\binom bh$ be the dimension of the charge-$h$ sector of $\Cb$. Write $T_h$ and $Q_h$ for the blocks of $T=A_0$ and $Q=A_1$ from charge $h$ to $h$ and $h-1$, respectively. Denote by $\mathcal S_{k,j}$ the span of length-$k$ words with $j$ letters $Q$. Different values of $j$ have disjoint block support. The $j$-click block has $P_j=\sum_{h=j}^b d_hd_{h-j}=\binom{2b}{b-j}$ independent coordinates. The rank is twice the sum of the word-span dimensions, by the first-step argument following Eq.~\eqref{eq:reduced-channel}.

\paragraph*{From polynomial rank tests to physical unitaries.}
We first explain why the rank tests can use matrices with freely chosen entries. For $1\le h\le b$, the columns of the evolution unitary with the input port in $\ket0$ have the form $\binom{T_h}{Q_h}$. As complex coordinates, these blocks are the projection of unrestricted square matrices of size $d_h+d_{h-1}$ onto the first $d_h$ columns, a surjective linear map. The unitary group is complex Zariski dense in square matrices. Indeed, a polynomial that vanishes on the group vanishes on $e^{izK}U_0$ for real $z$, Hermitian $K$ and unitary $U_0$, hence also for complex $z$ by the identity theorem. Polar decomposition then shows that it vanishes on all invertible matrices, so it vanishes identically. The same argument in each block gives density for products. We apply this argument to products of selected minors and $\det T$, which are polynomials in the entries alone, without complex conjugates. It suffices to find a nonzero value with $T_0=1$. This fixes the vacuum phase only for the witness. The polynomial with variable $T_0$ is then nonzero at some physical unitary. For fixed $t\ne0$, sectorwise Hermitian logarithms realize such a unitary as $e^{-itH}$. The squared modulus of the polynomial is then a nontrivial real-analytic function of $H$ in the full real vector space of number-conserving Hamiltonians. Its nonzero set is open, dense, and of full measure.

\paragraph*{Endpoint interpolation.}
For a polynomial witness, choose $T$ diagonal with distinct prime eigenvalues $\lambda_v$ on positive-charge basis states and eigenvalue one on the vacuum. Set all allowed entries of $Q$ to one. For a pair $(u,v)$ of target and source basis states separated by $j\ge1$ excitations,
\begin{equation}
 (T^aQ^jT^{k-j-a})_{uv}
 =(Q^j)_{uv}\lambda_v^{k-j}(\lambda_u/\lambda_v)^a .
\end{equation}
Enumerate the $P_j$ allowed pairs $(u_\alpha,v_\alpha)$ by $\alpha=1,\ldots,P_j$ and set $x_\alpha=\lambda_{u_\alpha}/\lambda_{v_\alpha}$ and $c_\alpha=(Q^j)_{u_\alpha v_\alpha}\lambda_{v_\alpha}^{k-j}$. For $k\geq k_j:=P_j+j-1$, consider the $P_j$ words $T^aQ^jT^{k-j-a}$ with $a=0,\ldots,P_j-1$. Arranging their allowed entries as columns of a square matrix $M$ gives $M_{\alpha,a+1}=c_\alpha x_\alpha^a$. Factoring $c_\alpha$ out of each row and applying the Vandermonde determinant formula yields
\begin{equation}\label{eq:sm-vandermonde}
 \det M=\left(\prod_{\alpha=1}^{P_j}c_\alpha\right)\prod_{1\leq\alpha<\beta\leq P_j}(x_\beta-x_\alpha).
\end{equation}
Each $c_\alpha$ is positive, since every allowed pair is connected by a path through the intermediate charge sectors. Moreover, uniqueness of prime factorization ensures that the ratios $x_\alpha$ are pairwise distinct, including those with the vacuum as the target. Hence $\det M\neq0$, establishing the linear independence of the selected words at $k=k_j$. Since $P_j$ strictly decreases with $j\ge1$, $k_j\le P_1$. Multiplication by invertible $T$ propagates this fullness to every later length. A single nonzero polynomial, the product of these minors and $\det T$, therefore gives all positive-click spans full at $k=P_1$ and thereafter.

The $P_1$ selected one-click words exhaust that sector at $k=P_1$. For $k<P_1$, any dependence of the shorter one-click words would give a dependence of a subset of the selected words after multiplying by $T^{P_1-k}$. Thus the one-click span has dimension $\min(k,P_1)$ at every length. The other spans are nondecreasing by invertibility, and the zero-click sector contributes one direction, $T^k$. For $n\ge2$ the rank grows strictly to $L^*=P_1+1$, then stays at
$2(1+\sum_{j=1}^bP_j)=4^b+2-\binom{2b}{b}$.

\paragraph*{Vacuum relaxation.}
Let $P_{\mathrm{vac}}=\proj{\vac}$ be the vacuum projector on $\Cb$. The channel $\Lambda$ fixes the vacuum. The positive operator $E=(\Lambda^*)^{P_1}(P_{\mathrm{vac}})$ is a sum of $W^\dagger P_{\mathrm{vac}}W$ over all length-$P_1$ words. The full $j$-click span contains every matrix unit $\ket{\vac}\bra v$ of source charge $j$. Hence $E$ is positive definite on every nonvacuum charge sector, is block diagonal in charge, and equals one on the vacuum. As $E\le\id$, some $\delta=\delta(H,t)>0$ obeys $\id-E\le(1-\delta)(\id-P_{\mathrm{vac}})$. Every block of $P_1$ resets removes at least a fraction $\delta$ of the remaining nonvacuum population. The trace distance to the vacuum is at most the square root of that population, which proves convergence including coherences.

\section{How fast does the memory grow?}\label{app:polyprefix}

The memory dimension first reaches the plateau in Eq.~\eqref{eq:letter-plateau} after exponentially many resets. How much memory is needed after a linear number of resets? Two counts constrain the contribution from records with $j$ clicks. One can count the possible emission times or the pairs of states the record can connect. We show that maximizing the smaller count over $j$ gives the correct exponential rate.

\paragraph*{Statement.}
Fix the sampling interval $t\ne0$. At each size $n\ge2$ there is an open dense set $\mathcal G_n(t)$ of full measure in the space of all number-conserving Hamiltonians. It satisfies both the tests of Sec.~\ref{app:u1} and the additional tests below. Choose any sequence $H_n\in\mathcal G_n(t)$. The same sets work for every reset budget.

Write $b=n-1$ and $q_n(L)=\lceil\log_2 m_{\mathrm{ex}}(L)\rceil$. With $h(x)=-x\log_2 x-(1-x)\log_2(1-x)$ and $h(0)=h(1)=0$, define
\begin{equation}
 A_\alpha(y)=\alpha h(y/\alpha),\qquad B(y)=2h((1-y)/2).
\end{equation}
For each fixed $\alpha>0$ the qubit cost obeys
\begin{equation}\label{eq:linear-rate}
 q_n(\lfloor\alpha b\rfloor+1)=bF(\alpha)+O_\alpha(\log b),\qquad
 F(\alpha)=\max_{0\le y\le\min(1,\alpha/2)}
 \min\{A_\alpha(y),B(y)\}.
\end{equation}
For any sequence of positive integers $L_n$ we also have
\begin{equation}\label{eq:reset-threshold}
 \lim_{n\to\infty}\frac{q_n(L_n)}{n}=2
 \quad\Longleftrightarrow\quad
 \lim_{n\to\infty}\frac{L_n}{n}=\infty .
\end{equation}
The forward implication holds for arbitrary number-conserving $H_n$. Neither result assumes a uniform relaxation rate.

\paragraph*{Counting records.}
Put $k=\lfloor\alpha b\rfloor$. At every length $k'\le k$ there are $\binom{k'}j\le\binom kj$ words with $j$ clicks, taking the binomial coefficient to be zero for $j>k'$. All these words share a set of $P_j=\binom{2b}{b-j}$ allowed matrix entries. The dimension of their span cannot exceed either count. Including the first reset and maximizing over prefixes gives
\begin{equation}\label{eq:two-counts}
 m_{\mathrm{ex}}(k+1)
 \le 2\sum_{j=0}^{\min(k,b)}
 \min\left\{\binom kj,\binom{2b}{b-j}\right\}.
\end{equation}
For integers $N\ge1$ and $0\le r\le N$ we use the elementary inequalities
\begin{equation}
 Nh(r/N)-\log_2(N+1)\le\log_2\binom Nr\le Nh(r/N).
\end{equation}
Indeed, in a binomial distribution with success probability $r/N$, the outcome $r$ is a mode and has probability between $1/(N+1)$ and one. For $r>0$, $Nh(r/N)$ increases with real $N\ge r$, as follows by differentiation. For $r=0$ it vanishes. Thus at $y=j/b$ the logarithms of the two counts in Eq.~\eqref{eq:two-counts} are at most $bA_\alpha(y)$ and $bB(y)$. Both functions are nonincreasing beyond $\alpha/2$ on their common domain. There are at most $b+1$ summands, giving the upper bound in Eq.~\eqref{eq:linear-rate}.

\paragraph*{Independent records.}
Let $c=\lfloor b/2\rfloor$. We first give a finite construction. For integers $s,p$ satisfying
\begin{equation}\label{eq:word-capacity}
 1\le p<c,\qquad 2p\le s,\qquad
 \binom sp\le\binom b{c-p},
\end{equation}
the generic rank at reset $2s+1$ is at least $2\binom sp^2$. The first half of a word selects an input and the second half selects an output. Each label is a binary string of length $s$ and weight $p$.

As in Sec.~\ref{app:u1}, we may test a polynomial minor with freely chosen charge-compatible entries of $T$ and $Q$. For each length-$s$ string of weight $r$ with $1\le r\le p$, allocate a reader state at charge $c+r$ and a writer state at charge $c-r$. The two zero strings share a root at charge $c$. All these states fit, since symmetry and unimodality give
\begin{equation}
 \binom sr\le\binom sp\le\binom b{c-p}
 \le\min\left\{\binom b{c-r},\binom b{c+r}\right\}
 \qquad(0\le r\le p).
\end{equation}
All allocated states have positive charge.

A letter $a$ acts by $A_0=T$ or $A_1=Q$. On a nonzero reader string, accept only its leading bit, shift left, and append zero. An empty reader reaches the root. At the root and on writer strings, shift left and append $a$, rejecting the transition if the old leading bit is one or the new weight exceeds $p$. Each accepted transition has amplitude one. Set $T\ket{\vac}=\ket{\vac}$ and set every unspecified entry to zero. A zero preserves the charge and a one lowers it by one.

For a reader $u$ and a writer $v$ of weight $p$, the only chronological word of length $2s$ connecting them is $uv$. The reader must match $u$ through its last one. Any one appended by the writer at step $i\le s$ would reach the leading position and kill the path at step $i+s\le2s$. The rest of the first $s$ letters must therefore be zeros. The last $s$ letters are the final writer string. Conversely, $uv$ succeeds. Hence at this witness
\begin{equation}
 {}_{\mathrm w}\!\bra v A_{w_{2s}}\cdots A_{w_1}\ket u_{\mathrm r}
 =\delta_{w,uv}.
\end{equation}
In the matrix whose columns are the vectorized $2p$-click words, these entries form an identity minor of order $\binom sp^2$. At fixed $b$ there are finitely many admissible pairs $(s,p)$ since $s\le\binom sp\le 2^b$. Each minor is a nonzero polynomial in the same allowed entries with $T_0=1$, even though its witness may depend on $(s,p)$. Their product with the tests in Sec.~\ref{app:u1} is therefore a nonzero polynomial. By the density argument there, all these minors are simultaneously nonzero on a generic set $\mathcal G_n(t)$ of physical Hamiltonians. The first reset supplies the factor of two.

\paragraph*{Matching the rate.}
On the interval in Eq.~\eqref{eq:linear-rate}, $A_\alpha$ increases from zero and $B$ decreases from two. Their minimum is positive in the interior and vanishes at $y=1$ if that point is included. Thus a maximizer $y_*$ satisfies $0<y_*<1$ and $F=F(\alpha)=A_\alpha(y_*)\le B(y_*)$. This also covers a maximum at the right endpoint $\alpha/2$ before the curves cross.

To accommodate integer rounding and the polynomial factors in the binomial estimates, choose the word parameters using a slightly smaller size,
\begin{equation}
 d=\left\lceil\frac{2\log_2(b+1)}{F}\right\rceil,\qquad
 b'=b-d,\qquad s=\lfloor\alpha b'/2\rfloor,\qquad
 p=\lfloor y_* b'/2\rfloor .
\end{equation}
For large enough $b$, $1\le p<c$, $2p\le s$ and $2s\le k$. Since $dy_*\ge1$ eventually, $c-p\ge b(1-y_*)/2$. Using monotonicity of $h$ up to $1/2$ and of $Nh(p/N)$ in $N$, we obtain
\begin{equation}
 \log_2\binom sp\le \frac{b'}{2}A_\alpha(y_*)=\frac{b'F}{2}
 \le\frac{b}{2}B(y_*)-\log_2(b+1)
 \le\log_2\binom b{c-p}.
\end{equation}
This proves Eq.~\eqref{eq:word-capacity}. Since $p/s=y_*/\alpha+O_\alpha(1/b)$ with $0<y_*/\alpha\le1/2$, the same entropy estimates give
$2\log_2\binom sp=b'F+O_\alpha(\log b)=bF+O_\alpha(\log b)$.
At $y_*=\alpha/2$ this is the central binomial estimate since $p=\lfloor s/2\rfloor$. The rank at reset $2s+1\le k+1$ now yields the lower bound in Eq.~\eqref{eq:linear-rate}.

\paragraph*{Two reset budgets.}
At $\alpha=1$ the maximum occurs at $y=1/2$, where $A_1(1/2)=1$ and $B(1/2)>1$. Thus the leading cost at reset $b+1=n$ is one memory qubit per input qubit. At $\alpha=2$, the timing count and the number of available matrix entries have the same exponential rate when
$h(y/2)=h((1-y)/2)$. The crossing is at $y=1/2$, so
\begin{equation}
 q_n(2b+1)=2b\,h(1/4)+O(\log b),\qquad 2h(1/4)\simeq1.623 .
\end{equation}
The cost is already larger than the storage requirement by a term linear in $n$, although the exact plateau is still exponentially far away.

\paragraph*{The reset threshold.}
For finite $\alpha$, $F(\alpha)<2$ since $B(y)$ equals two only at zero, where $A_\alpha$ vanishes. For every fixed $0<y<1$, $A_\alpha(y)\ge y\log_2(\alpha/y)\to\infty$ as $\alpha\to\infty$. Taking $y$ arbitrarily close to zero then shows $F(\alpha)\to2$.

If $L_n/n$ stays bounded on a subsequence, some fixed $\alpha$ bounds $L_n$ there by $\lfloor\alpha b\rfloor+1$. The upper bound from Eq.~\eqref{eq:two-counts} rules out a limiting cost of two qubits per input qubit, even without genericity. Conversely, if $L_n/n\to\infty$, every fixed linear budget eventually fits. Monotonicity of $q_n$ in $L$ gives $\liminf_{n\to\infty}q_n(L_n)/n\ge F(\alpha)$ for each fixed $\alpha$. Letting $\alpha$ grow and using $q_n(L_n)\le 2n-1$ proves Eq.~\eqref{eq:reset-threshold}. In particular, $\lceil n\log_2 n\rceil$ resets suffice.

\section{A fixed-error quadratic lower bound with number conservation}\label{app:robust}

We construct a channel for which a fixed fraction of the Choi weight is spread over order $D^2$ orthogonal directions, where $D=2^b$ is the dimension of $\Cb$. A waiting state emits its first excitation slowly. Once that excitation leaves, the remaining excitations leave more rapidly. The time of the first emission then determines how many excitations are likely to have left $\Cb$ by the end of the protocol. We realize this process to controlled accuracy with a single repeated unitary and a qubit port.

Take $b\ge256$, $d_k=\binom bk$, and $\dV=2D$. We use the largest even integer $c=2\lfloor b/2\rfloor$ at most $b$ to define the emission rate and compare the central sectors for both parities.

\subsection{One lowering operator and one repeated unitary}
Split a fixed basis of each charge sector $\mathcal H_k$ of $\Cb$ into a waiting set $\mathsf W_k$ and an active set $\mathsf A_k$ of sizes
\begin{equation}
 w_k=\lfloor d_k/2\rfloor,\qquad a_k=\lceil d_k/2\rceil.
\end{equation}
The vacuum is the sole active state at $k=0$. Put $\beta=\sqrt c/4$ and let $\ket{u_{k-1}}$ be the uniform unit vector on $\mathsf A_{k-1}$. Define the charge-lowering operator
\begin{equation}\label{eq:activationjump}
 B_k=\ket{u_{k-1}}\left(\sum_{i\in\mathsf W_k}\bra i+
 \sqrt\beta\sum_{i\in\mathsf A_k}\bra i\right),\qquad B\big|_{\mathcal H_k}=B_k\ (k\ge1),\qquad B\ket{\vac}=0.
\end{equation}
Thus every positive-charge basis vector has a nonzero image, and
$R=\|B\|^2=\max_{k\ge1}(w_k+\beta a_k)$.

Choose a prime $q_\star$ with $D<q_\star<2D$, as guaranteed by Bertrand's postulate, and write $[x]_{q_\star}$ for the least nonnegative residue of $x$ modulo $q_\star$. Index the $D$ basis vectors of $\Cb$ by $j=0,\ldots,D-1$, with the vacuum at $j=0$, and set
\begin{equation}
 \begin{aligned}
  \alpha_j&=2q_\star j+[j^2]_{q_\star},& P&=4q_\star^2+1,\\
  W\ket j&=e^{2\pi i\alpha_j/P}\ket j,&p&=(PM)^{-1},\\
  M&=\left\lceil10^6(1+R)^2\right\rceil.&&
 \end{aligned}
\end{equation}
The phases are distinct, $W^P=\id$, and all ordered nonzero phase differences are distinct modulo $2\pi$. Here is a direct proof. Since $0\le\alpha_j<2q_\star D<2q_\star^2$, two differences equal modulo $P$ are equal as integers. In
\begin{equation}
 \alpha_i-\alpha_j=\alpha_r-\alpha_s,
\end{equation}
the difference between the two residue differences has absolute value less than $2q_\star$, so the terms $2q_\star(i-j)$ and $2q_\star(r-s)$ force $i-j=r-s=\delta$. Reducing the remaining equality modulo $q_\star$ gives $\delta(i+j-r-s)=0$. For a nonzero difference, $0<|\delta|<D<q_\star$, so $\delta$ is invertible modulo $q_\star$. The sums and differences of the two ordered pairs therefore agree modulo the odd prime $q_\star$, giving $i=r$ and $j=s$ modulo $q_\star$. All indices lie between zero and $D-1$, so the pairs are identical. The vacuum phase is one.

To bound the number of resets, first estimate the largest sector dimension. For $r_m=4^{-m}\binom{2m}{m}$, the recurrence $r_{m+1}/r_m=(2m+1)/(2m+2)\le\sqrt{(2m+1)/(2m+3)}$ and $r_0=1$ give $r_m\le(2m+1)^{-1/2}$ by induction. Write $f_j(k)=2^{-j}\binom jk$ and $k_0=c/2$. For $b=c+1$, Pascal's identity gives $f_b(k)=[f_c(k)+f_c(k-1)]/2$, taking the binomial coefficient to be zero outside its range. Thus for either parity $d_{\max}/D=\max_k f_b(k)\le f_c(k_0)\le1/\sqrt{c+1}$. Since $\beta\ge1$,
\begin{equation}
 R\le\beta d_{\max}<D/4,\quad M=O(D^2),\quad P<16D^2+1,
\end{equation}
and the number of resets used below is $L=PM+1=O(D^4)=O(\dV^4)$.

Consider the channel
\begin{equation}\label{eq:weakcollision}
 \begin{split}
 \Lambda_p&=\Ad_W\circ\mathcal S_p,\\
 \mathcal S_p(X)&=\sqrt{\id-pB^\dagger B}\,X\sqrt{\id-pB^\dagger B}+pBXB^\dagger.
 \end{split}
\end{equation}
Here $pR<1/2$. Let $W_k$ denote the restriction of $W$ to the charge-$k$ sector of $\Cb$. For $1\le k\le b$, order the total-charge-$k$ sector by port occupation $0,1$ and define
\begin{equation}\label{eq:juliadilation}
 U_k=\begin{pmatrix}W_k&0\\0&W_{k-1}\end{pmatrix}
 \begin{pmatrix}
 \sqrt{\id-pB_k^\dagger B_k}&-\sqrt p\,B_k^\dagger\\
 \sqrt p\,B_k&\sqrt{\id-pB_kB_k^\dagger}
 \end{pmatrix}.
\end{equation}
The second matrix is unitary, as follows by singular-value decomposition of the rectangular $B_k$. Set $U_0=W_0$ on the total-charge-zero sector and choose any scalar phase on the remaining endpoint sector. The first block column yields the two Kraus operators of $\Lambda_p$ when the port starts in $\ket0$. We repeat $U=\bigoplus_kU_k$ at every step. Taking a Hermitian logarithm in each sector gives a number-conserving $H$ with $U=e^{-iH}$.

\subsection{A finite averaging estimate}
Write $\mathcal D[B](X)=BXB^\dagger-\{B^\dagger B,X\}/2$ and $\mathcal W=\Ad_W$. The averaged generator is
\begin{equation}\label{eq:secularaverage}
 \overline{\mathcal G}=\frac1P\sum_{t=0}^{P-1}\mathcal W^{-t}\mathcal D[B]\mathcal W^t
 =\sum_{i,j}|B_{ij}|^2\mathcal D[\ket i\bra j].
\end{equation}
Expanding the dissipator in matrix entries, each cross term between distinct directed edges carries a difference of phase differences. That nonzero frequency averages to zero over one period. Every edge lowers charge, so every frequency assigned to an edge is nonzero.

The exponentials used here are completely positive and trace preserving. For a single dissipator, $e^{t\mathcal D[B]}=\lim_{r\to\infty}\mathcal S_{t/r}^{\,r}$, and products of these channels give the same conclusion for finite sums of dissipators. We now bound the error at the finite step size $p=1/(PM)$. The estimates
\begin{equation}
 \begin{aligned}
  \|\mathcal D[B]\|_\diamond&\le2R,\\
  \|\mathcal S_p-e^{p\mathcal D[B]}\|_\diamond&\le8p^2R^2
 \end{aligned}
\end{equation}
follow by expanding the square root and the exponential. In detail, for $C=\sqrt{\id-pB^\dagger B}-\id$,
$\|C\|\le pR$ and $\|C+pB^\dagger B/2\|\le(pR)^2/2$. Thus the error from $\id+p\mathcal D[B]$ is at most $2p^2R^2$. The exponential remainder is at most $2e p^2R^2$.

Over one phase period, the rotation cancels and the channel is a product of $P$ conjugates of $\mathcal S_p$. Replacing these by their exponential approximations costs at most $8Pp^2R^2$. For generators $\mathcal G$ and $\mathcal H$ of completely positive, trace-preserving semigroups, whose sum also generates such a semigroup, the two-factor estimate is
\begin{equation}\label{eq:duhamel}
 \bigl\|e^{p\mathcal G}e^{p\mathcal H}
       -e^{p(\mathcal G+\mathcal H)}\bigr\|_\diamond
 \le \frac{p^2}{2}\|[\mathcal G,\mathcal H]\|_\diamond.
\end{equation}
Differentiate $e^{(p-s)(\mathcal G+\mathcal H)}e^{s\mathcal G}e^{s\mathcal H}$ and use
$[e^{s\mathcal G},\mathcal H]=\int_0^s e^{(s-u)\mathcal G}[\mathcal G,\mathcal H]e^{u\mathcal G}\,du$.
All exponential factors have forward time and diamond norm one. The two integrations give $p^2/2$. Applying Eq.~\eqref{eq:duhamel} successively to the phase conjugates $\mathcal G_s=\mathcal W^{-s}\mathcal D[B]\mathcal W^s$ gives the bound $p^2\sum_{s<t}\|[\mathcal G_s,\mathcal G_t]\|_\diamond/2$. Each commutator norm is at most $8R^2$, so this error is bounded by $2P^2p^2R^2$.
Consequently,
\begin{equation}\label{eq:finiteaveraging}
 \begin{aligned}
  \|\Lambda_p^P-e^{\overline{\mathcal G}/M}\|_\diamond&\le10R^2/M^2,\\
  \|\Lambda_p^{PM}-e^{\overline{\mathcal G}}\|_\diamond&\le10R^2/M\le10^{-5}.
 \end{aligned}
\end{equation}
Telescoping over $M$ periods gives the second estimate. Including the first reset, the full protocol has $L=PM+1$ steps.

\subsection{A classical cascade with a broad record}
Let $\Gamma=e^{\overline{\mathcal G}}$. On diagonal states, $\Gamma$ describes a continuous-time Markov process observed at time one. Let $P(j|i)$ be the probability to go from $i$ to $j$ in that time. A waiting basis state emits at rate one and enters a uniformly chosen active state in the next lower sector. An active state emits at rate $\beta$, again choosing uniformly in the next sector. The vacuum is absorbing. If $r_i$ denotes the total departure rate of state $i$, off-diagonal operators evolve as
\begin{equation}
 \Gamma(\ket i\bra j)=e^{-(r_i+r_j)/2}\ket i\bra j\quad(i\ne j).
\end{equation}
Ordering the reference before the output in this section, the normalized Choi state has the positive decomposition
\begin{equation}\label{eq:classicalchoi}
\begin{split}
 J(\Gamma)&=\ket v\bra v+\frac1D\sum_{j\text{ below }i}P(j|i)\ket{i,j}\bra{i,j},\\
 \ket v&=\frac1{\sqrt D}\sum_i e^{-r_i/2}\ket{i,i}.
 \end{split}
\end{equation}
There are no returns to a higher charge, so the diagonal survival probabilities are exactly $e^{-r_i}$. The summands in the second term are orthogonal to $\ket v$.

Starting from a waiting state of charge $k$, condition on the first emission at time $s\le1$. If emissions could continue without limit, the total count $Q_s$ at time one would satisfy $Q_s-1\sim\operatorname{Poisson}(\beta(1-s))$. The actual count is $\min(k,Q_s)$ since the vacuum is absorbing. Integrating over the first emission time gives, for $1\le q<k$, the probability of losing exactly $q$ excitations,
\begin{equation}\label{eq:broadloss}
 p_q=\int_0^1 e^{-s}e^{-\beta(1-s)}
 \frac{[\beta(1-s)]^{q-1}}{(q-1)!}\,ds\le\frac1\beta.
\end{equation}
For the inequality substitute $u=\beta(1-s)$, use $e^{-1+u/\beta}\le1$, and extend the resulting gamma integral to infinity. Each active output state in sector $k-q$ has probability $p_q/a_{k-q}$.

From the second term of Eq.~\eqref{eq:classicalchoi}, retain just the transitions from waiting inputs of charge $|k-k_0|\le\sqrt c/2$ to active outputs of charge $|h-k_0|\le\sqrt c$. Denote their sum by $K$, so $0\le K\le J(\Gamma)$. We show that
\begin{equation}\label{eq:componentbounds}
 \tr K\ge\frac1{40},\qquad \|K\|_\infty\le\frac{128}{D^2}.
\end{equation}

\paragraph*{Sector sizes.}
For either parity, $f_b(k)\ge(7/8)f_c(k)$ on $|k-k_0|\le\sqrt c$. This is immediate for $b=c$. For $b=c+1$ the ratio obeys
\begin{equation}
 \frac{f_b(k)}{f_c(k)}=\frac{c+1}{2(c+1-k)}
 \ge\frac{c+1}{c+2+2\sqrt c}>\frac78
 \qquad(c\ge256).
\end{equation}
For $0\le u\le k_0$ the even row satisfies
\begin{equation}
 \frac{f_c(k_0+u)}{f_c(k_0)}
 =\prod_{t=1}^u\frac{k_0-t+1}{k_0+t}
 \ge e^{-u^2/(k_0-u+1)},\qquad
 f_c(k_0)\ge\frac{1}{\sqrt{2c}} .
\end{equation}
The product bound follows by applying $\log(1-x)\ge-x/(1-x)$ term by term. The central bound follows by induction from $r_{m+1}/r_m=(2m+1)/(2m+2)\ge\sqrt{m/(m+1)}$ for $m\ge1$, starting at $r_1=1/2$. Symmetry of the even row covers negative offsets.

\paragraph*{Largest weight.}
For $|h-k_0|\le\sqrt c$, the preceding estimates give $\sqrt c\,f_b(h)\ge(7/8)e^{-16/7}/\sqrt2>1/16$, so $a_h\ge D/(32\sqrt c)$. The largest diagonal element of $K$ is at most $1/(D\beta a_h)\le128/D^2$ by Eq.~\eqref{eq:broadloss}.

\paragraph*{Total weight.}
The inner window $|k-k_0|\le\sqrt c/2$ contains at least $15\sqrt c/16$ charges. Their total normalized dimension is at least $(15/16)(7/8)e^{-8/15}/\sqrt2>1/3$. Since $w_k\ge d_k/3$ there, the waiting inputs carry weight at least $1/9$. The probability of a first emission by time one is $1-e^{-1}>3/5$. Conditional on its time $s$, Markov's inequality gives
\begin{equation}
 \Pr\{Q_s\le\sqrt c/2\}\ge1-\frac{2(1+\beta)}{\sqrt c}
 =\frac12-\frac2{\sqrt c}\ge\frac38.
\end{equation}
On this event the final charge lies in the outer window and is at least $k_0-\sqrt c>0$. These paths contribute to $K$. Multiplying the three bounds gives $\tr K\ge(1/9)(3/5)(3/8)=1/40$.

\subsection{Memory bound, relaxation, and stability}
By the first-reset identity, the normalized Choi state of $\Gamma\circ\tr_C\circ\Ad_U$ contains a positive component $K_E$ unitarily equivalent to $(\id_{R_C}/2)\otimes K$. Hence $\tr K_E\ge1/40$ and $\|K_E\|_\infty\le64/D^2$.

Equation~\eqref{eq:finiteaveraging} puts this comparison state within trace distance $10^{-5}$ of $\rho_L$. A rank-$r$ projector capturing weight at least $1-\epsilon$ of $\rho_L$ therefore satisfies
\begin{equation}
 1-\epsilon-10^{-5}\le1-\frac1{40}+\frac{64r}{D^2}.
\end{equation}
At $\epsilon=10^{-2}$ we obtain $m\ge r_\epsilon(\rho_L)>D^2/5000=\dV^2/20000$.

Finally, the exact finite-$p$ channel relaxes to the vacuum. In each positive-charge sector, its no-click block is $T_k=W_k\sqrt{\id-pB_k^\dagger B_k}$. An eigenvector with an eigenvalue of modulus one would have $B_kx=0$, hence $W_kx=\lambda x$. The spectrum of $W_k$ is simple, so $x$ would be a basis vector, contradicting the nonzero image of every basis column of $B_k$. Thus $\rho(T_k)<1$ for all $k>0$. On the positive-charge diagonal blocks, $\Lambda_p$ is triangular when the charges are ordered from highest to lowest, since a click lowers charge. Its diagonal maps $X\mapsto T_k X T_k^\dagger$ have spectral radii $\rho(T_k)^2<1$. Thus the total nonvacuum population tends to zero, which implies convergence in trace distance to the vacuum.

These spectral-radius inequalities are strict and persist under small number-conserving perturbations. At unit sampling time $\|e^{-i(H+\Delta H)}-e^{-iH}\|\le\|\Delta H\|$, so telescoping bounds the change in each channel through step $L$ by $L\|\Delta H\|$ in half-diamond distance. For $r\le D^2/5000$ the projector estimate has slack $1/40-10^{-2}-10^{-5}-64/5000=0.00219$. Thus $L\|\Delta H\|<0.002$ within the spectral-radius neighborhood preserves both conclusions.

\section{Linear approximate memory near a cyclic permutation}\label{app:linearapprox}

Let $P$ cycle the $n$ qubits and let $U$ conserve excitation number. Let $\mathcal R_{\Cb}$ and $\mathcal R_V$ denote vacuum replacement on $\Cb$ and $V$, respectively. Use $n$ fresh memory qubits for the first $n$ resets and apply no further controls.

Set $\zeta=\|U-P\|$ and denote by $\Lambda_X$ the channel on $\Cb$ induced by $X$. Since $\Lambda_P^b=\mathcal R_{\Cb}$ and $\|\Lambda_U-\Lambda_P\|_\diamond\le2\zeta$, telescoping gives
$\|\Lambda_U^b-\mathcal R_{\Cb}\|_\diamond\le2b\zeta$.
Thus $\Phi_\ell$ stays within $b\zeta$ of $\mathcal R_V$ in half-diamond distance for all $\ell\ge n$, because $\E_\ell=\Lambda_U^{\ell-1}\circ\E_1$ and $\Lambda_U \mathcal R_{\Cb}=\mathcal R_{\Cb}$. The implemented channel $\Ad_{U^{\ell-n}}\circ\Phi_n$ obeys the same bound since $U$ preserves the vacuum. The trajectory error is at most $2b\zeta$ uniformly in time.

Assume $L\ge n$, $2b\zeta\le\epsilon$ and $\epsilon+b\zeta<1$. For any admissible implementation, the step-$n$ isometry $W:V\to V\otimes\cache$ gives a system channel within $\epsilon+b\zeta$ of $\mathcal R_V$ in half-diamond distance. Testing the vacuum projector on each input gives
\begin{equation}
 A=(\bra{\vac}_V\otimes\id_{\cache})W,\qquad
 A^\dagger A\ge(1-\epsilon-b\zeta)\id_V .
\end{equation}
Thus $A$ is injective, so $\dim\cache\ge d_V$. The construction above attains equality.

For the cycle itself, $\zeta=0$ and the optimum is $d_V$ for every $0\le\epsilon<1$. To compare with Eq.~\eqref{eq:letter-smooth-bound}, view $\ket\Phi$ as $n$ Bell pairs. After $\ell$ resets, $k=\min(\ell,n)$ distinct input qubits have left the system. Their reference partners contribute $\id/2^k$ to $\rho_\ell$. The surviving pairs and the sites of $\Cb$ in the vacuum contribute pure factors. The $2^k$ nonzero eigenvalues are equal. Hence $R_\epsilon(L)=\lceil(1-\epsilon)d_V\rceil$ for $L\ge n$, strictly below the optimum when $\epsilon\ge1/d_V$.

For $2b\zeta<1$, the channel $\Lambda_U$ is mixing. Indeed, $\Delta=\Lambda_U^b-\mathcal R_{\Cb}$ satisfies $\Delta \mathcal R_{\Cb}=\mathcal R_{\Cb}\Delta=0$, so $\|\Lambda_U^{bq}-\mathcal R_{\Cb}\|_\diamond\le(2b\zeta)^q$. A sectorwise logarithm gives $P=e^{-itH_0}$ and $\|e^{-itH}-P\|\le |t|\|H-H_0\|$. Each $0<\epsilon<1$ thus admits an open neighborhood of $H_0$ with optimum $d_V$ for all $L\ge n$. It intersects the generic set of Sec.~\ref{app:u1}.

\section{Memory bounds for local spin chains}\label{app:num}

For Fig.~\ref{fig:letter-smooth} we use open chains of length $n=3,\ldots,6$, with a port at the first site, vacuum reset, unit sampling time, and $L=128$. The homogeneous XXZ Hamiltonian is
\begin{equation}
 H_\Delta=\frac12\sum_{i=1}^{n-1}
 (X_iX_{i+1}+Y_iY_{i+1}+\Delta Z_iZ_{i+1}),
 \qquad \Delta\in\{0,\tfrac12,1,\tfrac32\}.
\end{equation}
For each disordered Heisenberg chain we multiply bond $i$ at $\Delta=1$ by $J_i$ and add an on-site field $h_i(\id-Z_i)/2$. For each size and each seed $1,2,3$, we initialize NumPy's \texttt{default\_rng}, draw the $n-1$ couplings uniformly on $[0.5,1.5]$, then draw the $n$ fields uniformly on $[-0.5,0.5]$. In Fig.~\ref{fig:letter-smooth}(a) we first maximize over time for each instance and then take the median over instances. In panel (b) we take the median separately at each step. The band spans the three instances.

For the numerical calculation we order the output on $\Cb$ before the reference. For a basis ket $\ket x\otimes\ket y$, the excitation loss is $j=|y|-|x|$, where $|x|$ counts the occupied sites of $x$. Charge conservation makes the Choi matrix of $\Lambda^k$ block diagonal in $j$. The code initializes $J_{0,0}=\ket\Omega\bra\Omega$ with $\ket\Omega=\sum_x\ket{x,x}$ unnormalized, sets the other blocks to zero, and propagates
\begin{equation}
 J_{k+1,j}=\sum_{s=0}^1 (A_s\otimes\id)J_{k,j-s}(A_s^\dagger\otimes\id),
\end{equation}
with missing blocks set to zero. At reset $\ell$ we use $k=\ell-1$. Dividing the eigenvalues by $d_{\Cb}$ gives the normalized Choi spectrum of $\Lambda^k$. Each eigenvalue then contributes twice at half weight to the spectrum of $\rho_\ell$.

After diagonalizing the loss blocks and setting negative roundoff errors to zero, we renormalize the spectrum and count the eigenvalues needed to reach $1-\epsilon$. Across the $28$ chains, $128$ resets and two reported tolerances, both cumulative weights bracketing each threshold were more than $2.5\times10^{-10}$ from it. Direct propagation of selected full Choi matrices gave the same smooth ranks.

Table~\ref{tab:spinpeaks} illustrates why a late-time estimate can miss the cost of the transfer. At one percent error the bound at step 128 equals the input dimension for every chain in the table. The peak bound is larger in every case. In the six-spin chain, using the value at step 128 alone would miss the requirement of at least eight memory qubits at step 15.

\renewcommand{\thetable}{S\arabic{table}}
\begin{table}[ht]
\centering
\caption{Memory lower bounds for the homogeneous isotropic Heisenberg chain ($\Delta=1$). The peak is $R_\epsilon(128)$, $\ell_*$ is the first reset at which it is reached, and the last column of each group gives the single-step bound $r_\epsilon(\rho_{128})$. All bounds are Hilbert-space dimensions.}
\label{tab:spinpeaks}
\begin{ruledtabular}
\begin{tabular}{ccccc@{\qquad}ccc}
 & & \multicolumn{3}{c}{$\epsilon=10^{-2}$} & \multicolumn{3}{c}{$\epsilon=10^{-4}$} \\
\cline{3-5}\cline{6-8}
 $n$ & $d_V$ & Peak & $\ell_*$ & Step 128 & Peak & $\ell_*$ & Step 128 \\
\hline
3 & 8 & 10 & 4 & 8 & 12 & 5 & 8 \\
4 & 16 & 23 & 8 & 16 & 35 & 11 & 16 \\
5 & 32 & 59 & 11 & 32 & 98 & 17 & 36 \\
6 & 64 & 151 & 15 & 64 & 284 & 18 & 100 \\
\end{tabular}
\end{ruledtabular}
\end{table}

\section{Sensitivity of the Kraus rank in a Boolean oracle sketch}\label{app:oracle}

The sensitivity of the Kraus rank to small perturbations can also be illustrated using the Boolean oracle sketch of Zhao \emph{et al.}~\cite{Zhao2026}. Of $N$ labels, $q$ are marked ($0<q<N$). Each independent uniform draw $x$ applies $\id+(e^{i\theta}-1)\proj x$ if marked and $\id$ otherwise. For $e^{i\theta}\ne1$, all products of a fixed positive length lie in the span of $\id$ and the $q$ marked projectors. Those with at most one marked draw already span it. The unmarked labels ensure that the identity is independent of the marked projectors. Even an arbitrarily small phase thus gives the averaged channel Kraus rank $q+1$. This is the minimum environment dimension for an exact dilation of the average. Each individual stream acts unitarily.

\end{document}